%% file: main.tex
\documentclass[sigconf]{acmart}

\setcopyright{none}
\renewcommand\footnotetextcopyrightpermission[1]{}
\AtBeginDocument{%
  }

\usepackage[utf8]{inputenc}
\usepackage{graphicx}
\usepackage{amsmath}
\usepackage{verbatim}
\usepackage{soul}
\usepackage{url}
\usepackage{xcolor}
\usepackage{textcomp}
\usepackage{appendix}
\usepackage{enumitem}
\usepackage{xspace}
\usepackage{array}

\newcommand{\pseudosection}[1]{\vspace{0.1cm}\noindent \textbf{{#1}}~~}

\newif\ifanon
\anonfalse 

\ifanon
    \newcommand{\UMBC}{\textsc{OurUniv}\xspace}
    
    \newcommand{\MC}{\textsc{CC1}\xspace}
    \newcommand{\MCfull}{\textsc{Community\_College~1}\xspace}
    
    \newcommand{\PGCC}{\textsc{CC2}\xspace}
    \newcommand{\PGCCfull}{\textsc{Community\_College~2}\xspace}

\else
    \newcommand{\UMBC}{UMBC\xspace}
    
    \newcommand{\MC}{MC\xspace}
    \newcommand{\MCfull}{Montgomery College\xspace}

    \newcommand{\PGCC}{PGCC\xspace}
    \newcommand{\PGCCfull}{Prince George's Community College\xspace}

\fi

\begin{document} 

\title{Extending SFS Scholarships to Community Colleges:\\
Experiences with a New Pathway}

\ifanon
\else

\author{Alan T. Sherman}
\affiliation{%
  \institution{Univ.\ of Maryland, Balt.\ County}
  \city{Baltimore}
  \state{Maryland}
  \country{USA}}
\email{sherman@umbc.edu}
\orcid{0000-0003-1130-4678}

\author{Roberto Yus}
\affiliation{%
  \institution{Univ.\ of Maryland, Balt.\ County}
  \city{Baltimore}
  \state{Maryland}
  \country{USA}}
\email{ryus@umbc.edu}
\orcid{0000-0002-9311-954X}

\author{Linda Oliva}
\affiliation{%
  \institution{Univ.\ of Maryland, Balt.\ County}
  \city{Baltimore}
  \state{Maryland}
  \country{USA}}
\email{oliva@umbc.edu}
\orcid{0000-0003-0056-7819}

\author{Richard Forno}
\affiliation{%
  \institution{Univ.\ of Maryland, Balt.\ County}
  \city{Baltimore}
  \state{Maryland}
  \country{USA}}
\email{rforno@umbc.edu}
\orcid{0000-0002-9037-537X}

\author{Cheryl Dunigan}
\affiliation{%
  \institution{Univ.\ of Maryland, Balt.\ County}
  \city{Baltimore}
  \state{Maryland}
  \country{USA}}
\email{cdunigan@umbc.edu}
\orcid{0009-0007-7500-6246}

\fi

\begin{abstract}
\input{sections/s-Abstract}
\end{abstract}



\maketitle


\input{sections/s1-Introduction}

\input{sections/s2-Pathway}
\input{sections/s3-Results}

\input{sections/s4-lessons}
\input{sections/s5-recommendations}
\input{sections/s6-conclusion}


\section*{Acknowledgments}
\label{sec:acks}

\ifanon
\else
Support for this research was provided in part by the National Science Foundation under DGE grants 
1241576 (SFS), 1753681 (SFS), and 2438185 (Cyber+AI).
The new pathway project, funded under grants 1241576 and 1753681, 
took place before NSF's recent changes to its policies on
diversity, equity, and inclusion. We thank Geoffrey Herman for helpful comments.
\fi

\bibliographystyle{ACM-Reference-Format}
\balance
\bibliography{SFS-bib}

\end{document}

%% file: sections/s-abstract.tex
The federally funded \textit{CyberCorps®: Scholarship for Service (SFS)} program funds 
cybersecurity education in exchange for government service. 
We report \UMBC's 2016–-2021 experiment inducting SFS scholars at two partner 
\textit{community colleges (CCs)} before they transferred to \UMBC. 
Using program records from 2012 through spring 2026, and focusing on 71 BS scholars, 
we compare early CC inductees (G1), 
CC transfers inducted at \UMBC (G2), and 
direct \UMBC entrants (G3). 
G1 broadened participation and produced longer government-service obligations. 
It was broadly comparable to traditional pathways on graduation, internship participation, and cybersecurity-course performance.
It also showed slightly lower overall GPA and placement and success rates, concentrated in one partner and in AAS rather than AS/AA transfer tracks. 
The new pathway cost about 40\% more per scholar and required additional partner, subaward, and transfer administration. 
Our experience suggests that early CC induction can broaden access and lengthen service commitments 
when paired with deliberate partner selection, verified articulation, and early academic and internship support.

%% file: sections/s1-Introduction.tex
\section{Introduction} 
\label{sec:intro}

The cybersecurity workforce gap continues to challenge military and civilian agencies charged with 
protecting  systems and critical infrastructure. 
The \textit{National Science Foundation (NSF) }
CyberCorps\textsuperscript{\textregistered}: \textit{Scholarship for Service (SFS)} 
program~\cite{SFSweb}
addresses this need by funding students’ education at the BS, MS, and PhD levels
in exchange for post-graduation service in federal, state, local, tribal, or territorial government cybersecurity roles. 
Each year of support (even if only one semester) incurs one year of service.
BS students are supported for up to two years under the standard pathway, beginning in their junior year.
Since 2012, \UMBC
has participated in SFS, building on its 
interdisciplinary cybersecurity ecosystem, active research, and proximity to major federal employers.
In recent years, \UMBC has been one of the top producers in the nation of 
SFS scholars~\cite{nsf2024sfsbiennial}.

Over this period, \UMBC ran the SFS program as a cohort model. 
Each year we induct a small cohort of two to eight scholars, beginning in the fall or spring semester. 
We select scholars through interviews that assess, among other factors, their interest in cybersecurity and their commitment to government service. 
Once inducted, scholars form a cohort that collaborates online and in person, including each year in a week-long winter research study, monthly cohort meetings, and biweekly research talks.
The new pathway extends this cohort structure to students still at a CC.

For BS students, traditional SFS pathways at \UMBC and other schools recruit students 
after they enroll in four-year programs, 
including students who transfer from \textit{community colleges (CCs)}.
In 2016--2021, \UMBC was one of a few schools to pioneer a different approach, extending SFS upstream to high-performing students at CCs. \UMBC partnered with two nearby CCs:
\textit{\MCfull (\MC)} and \textit{\PGCCfull (\PGCC)}.
We inducted SFS scholars during their sophomore year at the CC, 
provided structured mentoring and a problem-centered learning experience with local government, and 
then supported their transfer to \UMBC. 

The model aims to
(1)~broaden access to SFS for talented students who begin at CCs,
(2)~smooth the transfer by building an SFS cohort \emph{before} students arrive on campus, and
(3)~maintain strong professional preparation through 
internships, research, cybersecurity enrichment activities, and career services, 
beginning at the CC.
It also addresses the affordability barrier CC students face in
transferring to a four-year university without the SFS program. Among scholars surveyed in this new
pathway, nearly two-thirds indicated that, without it, they could not
have afforded to transfer. 

\begin{figure}[t]
  \centering
\ifanon
\else
  \includegraphics[width=\columnwidth]{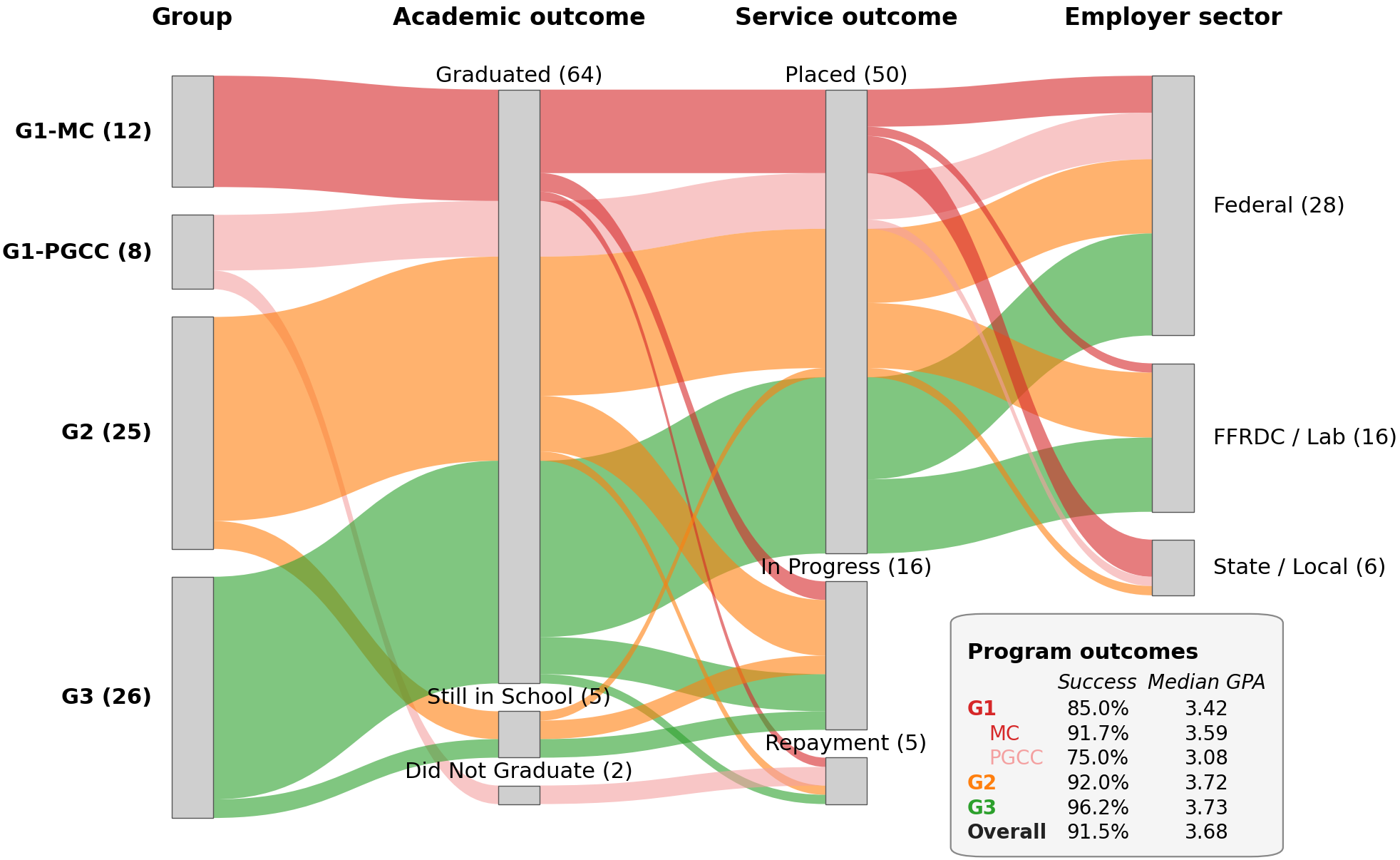}
\fi
  \caption{Flow of the 71 BS scholar records by entry group through academic outcome, service outcome, and first government employer sector. G1 is inducted at a partner CC (\textcolor[HTML]{D62728}{\MC} dark red, \textcolor[HTML]{F4A0A0}{\PGCC} light red); \textcolor[HTML]{FF7F0E}{G2} transfers from a CC and joins SFS at \UMBC; \textcolor[HTML]{2CA02C}{G3} enters \UMBC directly. Ribbon width is proportional to scholar count. The inset reports success rate (as defined in Table~\ref{tab:outcomes}) and median \UMBC GPA by group. G1 inductions ended in 2021, so nearly all G1 outcomes are determined; G2 and G3 include more recent cohorts.}
  \label{fig:sankey-grouped}
  \vspace{-0.1cm}
\end{figure}

This paper is a case study of our experiences with the pathway (2016--2021) and the broader SFS program at \UMBC (2012--2025), 
a completed experiment, since NSF evolved SFS to
embrace cybersecurity and artificial intelligence in 2025 and we
discontinued early CC induction.
We compare program outcomes for all
71 SFS BS scholars in three groups (Figure~\ref{fig:sankey-grouped}):
G1 inducted into SFS at a partner CC and then transferred to \UMBC (the new pathway); 
G2 transferred from a CC but inducted into SFS only at \UMBC; and 
G3 inducted at \UMBC with no CC background.
Because G2 and G3 share the direct-entry experience and differ mainly in CC background, 
G2 provides a natural comparison group
that helps distinguish CC-transfer background from early SFS induction.
This observational design cannot establish causes of group differences nor support broad social-policy recommendations.

To our knowledge, ours is the only study that examines the new pathway of extending SFS scholarships to CCs. Other case studies explore more generally how cybersecurity CC students can transfer to a four-year
school to complete a BS. For example, 
Wetzel~\cite{wetzel2017} reports on her experiences with two students transferring from CCs into the SFS program at the New Jersey Institute of Technology. 
Toward her goal of enabling students to complete the program within two years, 
her main advice is to act proactively. We agree.
Payne and Costanzo~\cite{ODUweb} study cybersecurity pathways between three CCs and universities in Virginia, including the role of articulation agreements.
Tulsa Community College~\cite{Oaklahomaweb}
and the University of Oklahoma Polytechnic Institute at OU-Tulsa established 
a streamlined pathway to earn a BS in cybersecurity.

Our central finding is that early CC induction is viable but involves tradeoffs. 
The new pathway broadened participation and lengthened government-service commitments while maintaining comparable graduation, internship participation, and cybersecurity-course performance. 
The pathway also showed lower overall GPA and placement and success rates, with academic risk concentrated in one partner and in the \textit{associate of applied science (AAS)} track.
The AAS track prepares students for the workforce, rather than the \textit{associate of science and associate of arts (AS/AA)} tracks, which prepare students for transfer. The broader participation and longer commitments cost more per scholar and added administrative work.

Our contributions include:
(1)~the first study of a pathway to extend SFS scholarships to CCs;
(2)~evidence that the new pathway is broadly comparable on several core outcomes while increasing diversity and service commitment, with identifiable tradeoffs in cost, placement timing, and academic risk;
(3)~measurement of its costs; and 
(4)~transferable lessons on what worked and what did not, for programs that want to replicate or improve the
effort.

An extended version of this paper~\cite{CCgithub} adds details including 
a broader analysis of the UMBC SFS program,
related international programs, and 
interviews with UMBC SFS alumni and faculty leading similar programs at other schools.

%% file: sections/s2-Pathway.tex
\section{A New Pathway and Its Partners}
\label{sec:design}

Motivation to extend SFS scholarships to CCs grew from three ideas:
encouraging CC students to study cybersecurity increases the pool of
people who might eventually serve in government; CCs enroll many capable students; and supporting CCs is part of an
efficient national strategy to develop job skills. Between fall 2016 and 2021, we inducted 21 scholars at the partner CCs. One did not transfer to
\UMBC, leaving 20 BS scholars (12 from \MC, 8 from \PGCC) of whom 17 (85.0\%) completed, or remain on track to complete, their degree and service obligation. Funding began with supplements to our first SFS grant and
continued as a centerpiece of our second. Our third grant supported
only the traditional pathway, inducting scholars at \UMBC in their
junior year and considering transfers from any CC.

We partnered with \MC and \PGCC because they are major nearby CCs with
established \UMBC relationships and well-developed cybersecurity
programs, each designated a \textit{National Center of Academic Excellence in Cyber Defense (CAE-CD)} two-year institution. 
\ifanon
\else
    The two serve demographically different counties in the greater Washington, DC  area and reach different talent pools by design. 
\fi
From \MC we recruited
mainly from the AS/AA program in
\textit{computer science (CS)}, whose students were better prepared to
transfer. From \PGCC, many interested students
were in the AAS program in
cybersecurity, with some in the AS program in \textit{information
systems (IS)}. 
This difference in CC degree track was later associated with a difference in academic outcomes
(Section~\ref{sec:lessons}).

\pseudosection{Program Design and Implementation.}
The new pathway required operational mechanisms that the traditional
\UMBC-only model did not provide. At each partner CC we identified a
faculty member as the CC \textit{principal investigator (PI)}. The CC PIs advertised the program, screened
applicants, mentored students, and arranged local activities.

\paragraph{Recruitment and Selection.}
At each partner CC, our CC PI advertised the program through emails,
websites, fliers, and classes (cybersecurity, CS, IS). 
The CC PIs knew many candidates personally through courses and laboratory
experiences. With our partners, we aimed to fill a cohort of
approximately four new-pathway students each year. 
Consistent with how we recruited students at \UMBC,
we sought students with a demonstrated passion for cybersecurity,
relevant experience, excellent performance in technical courses,
commitment to public service, likelihood of obtaining a security
clearance, and willingness to contribute to the cohort. We placed
significant weight on references from partner faculty who knew the
applicants. Initially we delegated selection to the CC PIs; later,
after an unsuccessful experience with a student from one partner, we
made the final selection ourselves after interviewing the finalists
the CC PIs identified.

\paragraph{Building the cohort before transfer.}
To form the cohort early, we organized special
meetings attended by all SFS scholars across the three schools: a fall
kickoff at \MC and an early-spring midterm checkpoint at \PGCC. At the
kickoff, we introduced team members, identified resources, and set
expectations. At the checkpoint, we invited a county IT staff member to explain how the county handled its cybersecurity
challenges. We also required all scholars to participate in a one-week
research study at \UMBC.  
During the study, scholars completed an
intensive, collaborative examination of campus security (e.g., firewall
access workflows, shadow-IT risk in research administration,
cyber-physical controls in new facilities, and the security of \UMBC's
integration of AI into its website search). Carried out since 2017 in
partnership with the \textit{Division of Information Technology
(DoIT)}, several of these studies led to peer-reviewed publications~\cite{sherman_project-based_2017,
sherman_sfs_2019,
golaszewski_project-based_2020,
orr2024shadow}
and recommendations to DoIT leadership.

\paragraph{Financial and subaward mechanics.}
\UMBC issued a subaward to each partner that funded the new-pathway
students at the CC, the CC PIs, and local activities. Each
partner paid student tuition, stipends, and professional expenses.

\pseudosection{Challenges.}
The pathway's challenges include financial cost, administrative
complexity, and helping students through the transition to a four-year school. Although CCs are far less expensive than four-year
schools, the pathway funds scholars for three rather than two years.
Administrative challenges include building and maintaining partner relationships, overseeing selection and monitoring, organizing
enrichment activities, and managing subawards to CCs that may be
inexperienced with such mechanisms. Many CC-to-four-year transfers
experience \emph{transfer shock}~\cite{hills1965transfer,laanan2001transfer},
especially when the CC program was a vocational rather than a
college-transfer track. Because SFS resources are finite, support for CC students comes at the expense of traditional-pathway students, including other CC transfers.

%% file: sections/s3-Results.tex
\section{Comparing Three Pathways}
\label{sec:results}

We analyze student progress through pathways G1, G2, and G3.

\pseudosection{Method and Data.}
Our dataset is \UMBC's SFS program records through spring~2026, covering
all scholar records under the program's three NSF awards (2012--2025),
supplemented with \textit{U.S. Office of Personnel Management
 (OPM)} tracking data for employer-level placement
detail. For each scholar, the dataset includes demographics (race/ethnicity;
gender; citizenship), academic records (UMBC GPAs and, for G1, CC GPAs; degree
program; graduation status), program milestones (funded semesters,
internships), and post-graduation outcomes.

We compare the 71 BS scholars (one record each) in three groups. We exclude graduate records because comparing undergraduate to graduate records would confound pathway effects with degree-level differences. The groups are G1 ($n{=}20$; 12 from \MC, 8 from \PGCC), G2 ($n{=}25$; from 9 Maryland CCs), and G3 ($n{=}26$).

Each scholar is in one of three statuses: \emph{placed} (in a government cybersecurity position), in \emph{repayment} (never placed, or placed and left government early), or \emph{in progress} (still in school or still seeking placement). An outcome is \emph{determined} once the scholar is placed or in repayment. \emph{Placement} rate is placed divided by determined. \emph{Success rate} is the share of all scholars not in repayment, so scholars in progress count as successes. A scholar counts as interned only for an internship at a government agency, and participation is computed among scholars required to intern.\footnote{Early single-year scholars who graduated the spring after a fall induction were exempt from the internship requirement under the rules then in force, and we exclude them from the denominator.} Service owed is $\lceil s/2 \rceil$ years for $s$ funded semesters, where $s$ includes CC-funded semesters for G1.

\pseudosection{Ethical Considerations.} \UMBC's IRB approved the study. 
We analyzed a de-identified extract of program records and report only group- and partner-level results. Survey participation was voluntary.

\pseudosection{Access and Diversity.}
The groups differ in diversity (Table~\ref{tab:demographics}):
G1 is 85.0\% non-White,
G2 32.0\%, and G3 19.2\%. Black scholars are 45.0\% of
G1 but 12.0\% and 11.5\% of G2 and G3; Hispanic scholars 25.0\% versus
4.0\% and 3.8\%. Within G1, \PGCC (a Predominantly Black
Institution) contributed a cohort that is 
87.5\% non-White, 
while \MC drew a
more distributed group, reflecting the distinct communities each college
serves. The G1--G2 gap is the most informative comparison: both are CC-transfer
populations, yet G1 is 85\% non-White and G2 only 32\%. 
The 25 G2 scholars came from 9 CCs, 
including three scholars from \MC and one from \PGCC.

\begin{table}[tb]
  \centering
  \caption{Demographic composition of BS scholars by group, as coded in program records.
  ``Other'' includes multiracial identities. Gender percentages are of scholars with recorded data (one G3 scholar has none).
  }
  \label{tab:demographics}
  \small
  \setlength{\tabcolsep}{4pt}
  \begin{tabular}{l rr rr rr rr rr}
    & \multicolumn{2}{c}{G1 (20)} & \multicolumn{2}{c}{\MC (12)}
    & \multicolumn{2}{c}{\PGCC (8)} & \multicolumn{2}{c}{G2 (25)}
    & \multicolumn{2}{c}{G3 (26)} \\
    \cmidrule(lr){2-3}\cmidrule(lr){4-5}\cmidrule(lr){6-7}\cmidrule(lr){8-9}\cmidrule(lr){10-11}
    & $n$ & \% & $n$ & \% & $n$ & \% & $n$ & \% & $n$ & \% \\
    \midrule
    White    &  3 & 15.0 &  2 & 16.7 & 1 & 12.5 & 17 & 68.0 & 21 & 80.8 \\
    Black    &  9 & 45.0 &  3 & 25.0 & 6 & 75.0 &  3 & 12.0 &  3 & 11.5 \\
    Hispanic &  5 & 25.0 &  4 & 33.3 & 1 & 12.5 &  1 &  4.0 &  1 &  3.8 \\
    Asian    &  1 &  5.0 &  1 &  8.3 & 0 &  0.0 &  3 & 12.0 &  1 &  3.8 \\
    Other    &  2 & 10.0 &  2 & 16.7 & 0 &  0.0 &  1 &  4.0 &  0 &  0.0 \\
    \midrule
    non-White      & 17 & 85.0 & 10 & 83.3 & 7 & 87.5 &  8 & 32.0 &  5 & 19.2 \\
    \midrule
    Male & 15 & 75.0 & 9 & 75.0 & 6 & 75.0 & 14 & 56.0 & 20 & 80.0 \\
    Female & 5 & 25.0 & 3 & 25.0 & 2 & 25.0 & 11 & 44.0 & 5 & 20.0 \\
  \end{tabular}
\end{table}

\pseudosection{Graduation, GPA, and Transfer Shock.}
Graduation rates are comparable across groups (Table~\ref{tab:outcomes}):
G1 90.0\%, G2 88.0\%, G3 92.3\%. \MC graduated 12/12; both scholars who left without a degree are \PGCC scholars with \UMBC GPAs near 1.70. Among
determined outcomes, G2 and G3 place at 94.1\% and 95.0\% while G1 is
lower at 83.3\% (\MC 90.0\%, \PGCC 75.0\%). The G2--G3 near-equality
indicates that, for the analyzed students, transferring from a CC does not by itself impair
completion. CC-transfer scholars who enter SFS through the standard
process are
descriptively similar to direct-entry peers.

\begin{table}[tb]
  \centering
  \caption{Program outcomes for BS scholars. Percentages in the first five rows are shares of all scholars in the group. A scholar's outcome is determined once they are placed or in repayment. Placement rate is placed divided by determined. Success counts every scholar not in repayment, including those in progress.}
  \label{tab:outcomes}
  \small
  \setlength{\tabcolsep}{3pt}
  \renewcommand{\arraystretch}{1.2}
  \begin{tabular}{@{}>{\raggedright\arraybackslash}p{1.7cm}ccccc@{}}
    & G1 (20) & \MC (12) & \PGCC (8) & G2 (25) & G3 (26) \\
    \midrule
    Graduated                & 18 (90.0\%) & 12 (100.0\%) & 6 (75.0\%)  & 22 (88.0\%) & 24 (92.3\%) \\
    Placed                   & 15 (75.0\%) &  9 (75.0\%)  & 6 (75.0\%)  & 16 (64.0\%) & 19 (73.1\%) \\
    In progress              &  2 (10.0\%) &  2 (16.7\%)  & 0 (0.0\%)   &  8 (32.0\%) &  6 (23.1\%) \\
    Repayment  &  3 (15.0\%) &  1 (8.3\%)   & 2 (25.0\%)  &  1 (4.0\%)  &  1 (3.8\%)  \\
    Determined              & 18 (90.0\%) & 10 (83.3\%)  & 8 (100.0\%) & 17 (68.0\%) & 20 (76.9\%) \\
    \midrule
    Placement rate          & 83.3\%      & 90.0\%       & 75.0\%      & 94.1\%      & 95.0\%      \\
    Success rate             & 85.0\%      & 91.7\%       & 75.0\%      & 92.0\%      & 96.2\%      \\
  \end{tabular}
\end{table}

G2 and G3 are
nearly identical (medians 3.72 and 3.73; Table~\ref{tab:gpa}), again suggesting that CC transfer per se does
not impair performance. 
G1's lower mean (3.29) is pulled down by the two \PGCC non-graduates; 
its median (3.42) is closer, and the median GPA of \MC scholars is 3.59. 
Transfer shock (i.e., the paired CC$\to$\UMBC GPA change,
measurable only for G1 because program records hold CC GPAs only for scholars inducted at a CC) is highly uneven by partner. \MC declines
modestly while the six paired \PGCC scholars decline more
(mean $-0.67$), though the \PGCC median decline ($-0.28$) shows the steep
mean is driven largely by the two non-graduates. 

\begin{table}[tb]
\centering
  \caption{Final \UMBC GPA, and paired CC$\to$\UMBC change (transfer shock) for G1.}
  \label{tab:gpa}
  \small
  \setlength{\tabcolsep}{4pt}
  \begin{tabular}{l ccccc}
    & G1 & \MC & \PGCC & G2 & G3 \\
    \midrule
    GPA (mean)       & 3.29 & 3.57 & 2.86 & 3.65 & 3.69 \\
    GPA (median)     & 3.42 & 3.59 & 3.08 & 3.72 & 3.73 \\
    \midrule
    Shock $\Delta$ (mean)   & $-0.30$ & $-0.11$ & $-0.67$ & --- & --- \\
Shock $\Delta$ (median) & $-0.21$ & $-0.02$ & $-0.28$ & --- & --- \\
  \end{tabular}
  \vspace{-0.1cm}
\end{table}

\paragraph{Cybersecurity coursework.}
Overall GPA reflects a scholar's full program, including general-education and prerequisite courses where transfer effects concentrate. To examine the program's subject domain, we extracted from CS-major transcripts the grades earned in selected cybersecurity courses commonly taken in \UMBC's curriculum.\footnote{Restricted to CS majors, who form the majority; other majors follow different course sequences.} \UMBC's CS cybersecurity track requires two security courses,
\emph{CMSC~426 (Computer Security)} and \emph{CMSC~487 (Network Security)}; scholars also frequently take special-topics security electives (\emph{CMSC~491}, in sections such as Active Cyberdefense, Cybersecurity Research, Malware Analysis, and Data Privacy).\footnote{CMSC~487 became a track requirement in 2021, so few scholars in our window had taken it; we therefore exclude it from the group comparison.}

Across the security courses, performance is uniformly high and far more even across groups than overall GPA. 
The median grade over all courses
is an A for all three groups, and the share of course grades that are A is consistently high 
(i.e., 83\% for G1, 97\% for G2, and 97\% for G3). 
The overall-GPA gap does not appear in the selected cybersecurity courses we analyzed; in those courses, all three groups perform at a comparably high level.
Our findings are consistent with those of Bahr et al.~\cite{bahr2023investigating}, who found
few statistically significant differences in STEM course outcomes between transfer and non-transfer pathways.

\pseudosection{Internships and Employment.}
Internship participation is similar across groups
(Table~\ref{tab:intern}): 75.0\% of G1, 81.8\% of G2, 78.9\% of G3.
G1 differs most in \emph{repeat} internships: 25.0\%
completed two government internships, versus 18.2\% and 15.8\%, likely because early entry provides an extra funded summer. The sector
mix also differs. 
G1 internships skewed toward state/local agencies, and
about one-third of placed G1 graduates entered state or local roles.
These statistics reflect the design of pairing CC scholars with
nearby government partners and G1's higher share of permanent residents,
who face clearance barriers to federal roles. 
The same pattern appears in employment: among placed scholars, with \textit{Federally Funded Research and Development Centers (FFRDCs)}\footnote{FFRDCs are public-private partnerships that, among other tasks, conduct research for the U.S. Government.} and labs counted as federal, the federal-sector  rate is 66.7\% for G1 against 93.8\% for G2 and 100\% for G3.
The remaining G1 placements are in state and local roles, which also satisfy the SFS obligation. G2
mirrors G3 closely.

\begin{table}[tb]
  \centering
  \caption{Internship participation and sector for BS scholars. 
  ``Required (Req.) to intern'' counts scholars subject to the internship requirement (Footnote 1). 
  ``Interned'' counts scholars with at least one government internship, as a share of those required to intern. Sector rows count all government internship placements.  }
  \label{tab:intern}
  \small
  \setlength{\tabcolsep}{4pt}
  \renewcommand{\arraystretch}{1.2}
\begin{tabular}{@{}>{\raggedright\arraybackslash}p{1.6cm}ccccc@{}}
    & G1 (20) & \MC (12) & \PGCC (8) & G2 (25) & G3 (26) \\
    \midrule
    Req.\ to intern  & 20 & 12 & 8 & 22 & 19 \\
    Interned (gov.)  & 15 (75.0\%) & 10 (83.3\%) & 5 (62.5\%) & 18 (81.8\%) & 15 (78.9\%) \\
    Two internships  & 5 (25.0\%) & 3 (25.0\%) & 2 (25.0\%) & 4 (18.2\%) & 3 (15.8\%) \\
    \midrule
    \multicolumn{6}{l}{\emph{Sector (count of all government  internship placements)}} \\
    Federal       & 5  & 3  & 2 & 11 & 13 \\
    FFRDC / Lab   & 2  & 1  & 1 &  6 &  3 \\
    State / Local & 13 & 9  & 4 &  5 &  2 \\
  \end{tabular}
  \vspace{-0.1cm}
\end{table}

\pseudosection{Service Yield and Time to Mission.}
The pathway's core return to NSF is service. G1 scholars owe
substantially longer obligations (mean 3.00 years) than G2 (1.69)
or G3 (1.53). Combining obligation length with placement probability, G1
delivers 2.50 expected service-years per determined scholar,  57\% more
than G2 (1.59) and 72\% more than G3 (1.45), which are nearly identical to each
other (Table~\ref{tab:service}).
Part of this gap reflects scholars' choices since some G2 and G3 scholars requested support for only a short period, whereas G1 scholars needed support across the full program.

\begin{table}[tb]
  \centering
  \caption{Service-yield for scholars. 
  $E[\text{service}] = \Pr(\text{placed}) \times \bar{s}_{\text{placed}}$; 
  for G1, service owed includes CC-funded semesters. 
  $\bar{s}_{\text{placed}}$ is the mean service owed by placed scholars.}
  \label{tab:service}
  \small
  \setlength{\tabcolsep}{5pt}
  \begin{tabular}{l ccccc}
    & Det. & Placed & $\Pr(\text{placed})$ & $\bar{s}_{\text{placed}}$ & $E[\text{service}]$ \\
    \midrule
    G1    & 18 & 15 & 0.833 & 3.00 & 2.50 \\
    G2    & 17 & 16 & 0.941 & 1.69 & 1.59 \\
    G3    & 20 & 19 & 0.950 & 1.53 & 1.45 \\
  \end{tabular}
  \vspace{-0.1cm}
\end{table}

That longer obligation comes with a slower start. Among placed scholars,
G1 takes a median 171 days to begin service, versus 79 for G2 and 73 for
G3.  G1's delay reflects its higher permanent-resident share
(all three BS permanent residents are G1 scholars) and its state/local
orientation, which routes scholars around the clearance-dependent
federal pipeline. 

\paragraph{One cross-cutting pattern.}
Among the 71 BS scholars, the clearest correlate of placement is internship completion.
Scholars who completed a government internship were placed far more often than those who did not: 39 of 48, versus 2 of the 13 who were required to intern but did not.
Cross-tabulating each categorical variable against placement shows only the patterns already visible above (i.e., the internship--placement link and the
pathway--diversity gradient where G1$\leftrightarrow$non-White is the strongest
association in the data). We also fit a logistic model for program
failure, but with only six failure events among BS scholars, the estimates are unreliable (too few events per predictor), so we draw no conclusions from it. The descriptive
result that matters is that G2 does not differ materially from G3 on any
outcome we measured, which is what 
supports interpreting G1 differences as associated with early induction.

%% file: sections/s4-lessons.tex
\section{What Worked, What Didn't, and Why}
\label{sec:lessons}

We draw three conclusions.
In this study, transferring from a CC by itself was not associated with different SFS outcomes.
The observed differences are most consistent with one design choice: 
inducting scholars early at the CC.
The magnitude of the risks varied far more by partner than by pathway.

\pseudosection{CC Transfer Is Not the Variable.}
G2 and G3 are alike on every outcome we measured: mean \UMBC GPA (3.65
vs.\ 3.69), placement among determined outcomes (94.1\% vs.\ 95.0\%),
success rate (92.0\% vs.\ 96.2\%), internship participation (81.8\% vs.\
78.9\%), and median time to mission (79 vs.\ 73 days). A scholar who
transferred from a CC and joined SFS at \UMBC had outcomes similar to one who entered \UMBC directly. Because G1 and G2 share a CC background, that background does not explain the G1 differences. The open question is what early induction gains and costs.

\pseudosection{The Early-Induction Tradeoff.}
Funding students a year earlier, and recruiting them at designated partner CCs, is what reaches a different population and secures longer service. It also brings more academic risk and a higher cost per scholar.

\paragraph{Benefits.}
The diversity difference is large, and the ordinary
transfer pathway did not produce it: G1 is 85\% 
non-White against 32\% for G2 and 19\% for G3,
and the G1--G2 gap shows that recruiting at the partner CCs reached a community that ordinary CC transfer did not. Early induction also secures markedly
longer service. Placed G1 graduates owe about three years on average, against
roughly 1.6 for G2 and G3. Expressed as expected service
per determined scholar, G1 returns 2.50 years to G2's 1.59 and G3's 1.45.

\paragraph{Risks.}
Early induction means committing with less information about each
scholar and supporting some through a longer, harder trajectory. G1's
median GPA (3.42), placement rate (83.3\%), and success rate (85.0\%) all
trail the direct-entry baseline, and its placed scholars take longer to
reach mission (median 171 days vs.\ 73--79). 
Because G2 matches G3, these patterns are not explained by CC-transfer background alone.
The risk does \emph{not} show up in professional engagement:
internship participation is essentially equal across groups (75.0\%,
81.8\%, 78.9\%), and G1 actually completes \emph{two} government
internships at over 1.5 times G3's rate, a direct benefit of the extra
funded summer.

\paragraph{Cost.}
Whether the pathway is ``worth it'' financially depends on the
accounting unit. We estimate some cost figures with the intent to show relative magnitudes, not exact per-scholar accounting. We apply current published tuition, stipend, and allowance rates, rather than reconstructing the rates in effect during each scholar's specific years of support (historical per-year rates across award periods were not consistently available). \textit{Per scholar} it is unambiguously more expensive: an extra funded year makes a G1 scholar cost about
\$134{,}000 against \$95{,}000 for G2 or G3, a premium near 40\% 
that holds regardless of the service-year assumptions. \textit{Per expected service-year}
the comparison can reverse, because G1 scholars deliver much more
service (Table~\ref{tab:cost}).  \MC costs 21\% \emph{less} per
service-year than the baseline and \PGCC sits near parity. For a roughly 40\% higher per-scholar investment, a program obtains a more diverse cohort that owes about twice the service, while accepting more academic risk and a slower first placement. 

\begin{table}[tb]
  \centering
  \caption{Estimated cost per expected service-year. Per-scholar cost uses annual figures of \$16{,}467 (\UMBC), \$8{,}027 (\MC), and \$8{,}672 (\PGCC) tuition plus a \$25{,}000 stipend, and a \$6{,}000 professional-development allowance, but excludes administrative overhead. G1 scholars are funded for one year at the CC plus two at UMBC (1+2 yr); the baseline is two years at UMBC (0+2 yr). The baseline pools G2 and G3.}
  \label{tab:cost}
  \small
  \setlength{\tabcolsep}{5pt}
  \begin{tabular}{l c c c}
    & Cost/scholar & $E[\text{service}]$ & Cost / $E[\text{service}]$ yr \\
  \midrule
    \MC       & \$133{,}961 & 2.70 & \$49{,}615 \ ($-21\%$) \\
    \PGCC     & \$134{,}606 & 2.25 & \$59{,}825 \ ($-5\%$) \\
    Baseline  & \$94{,}934  & 1.51 & \$62{,}870 \\
  \end{tabular}
  \vspace{-0.1cm}
\end{table}

\pseudosection{Partner and Degree Track.}
The risk side concentrates
almost entirely in one partner. \MC scholars closely resemble the
direct-entry baseline, whereas \PGCC scholars account for nearly all of
G1's academic difficulty, consistently across graduation, placement,
GPA, and transfer shock. The two partners also reach different talent pools by
design (i.e., \PGCC contributes the cohort's strong Black representation, \MC
its Hispanic representation). \PGCC's overall completion-or-transfer rate is 32\%~\cite{ipeds}; a 75\% graduation rate among \PGCC SFS scholars sits well above it, which suggests that structured support reduced, but did not remove,
the gap.

CC degree track splits the same way as partner. Within G1,
scholars who arrived through an AS/AA track graduated
at 100\% (11/11) and placed in every determined case (10/10),  with a median \UMBC GPA of 3.56; scholars from an AAS track graduated at
75\% (6/8) and placed in 57\% (4/7), with a median GPA of 3.29 (mean 3.00, pulled down by the two non-graduates). The effect is entangled with
partner, since \MC supplied 10 of the 11 AS/AA scholars and \PGCC 6 of the 8 AAS scholars (one scholar's CC track is unrecorded). So, curriculum and institution cannot be fully separated in our
sample, but both point the same way. 
The practical lesson is to recruit from college-transfer tracks and to expect a vocationally weighted partnership to require more investment in prerequisite preparation.
More G1 scholars major in IS
(50.0\% against 11.5\% of G3), carrying fewer of the mathematics
prerequisites CS and \textit{computer engineering (CE)} require.

\pseudosection{Limitations.}
Several limitations qualify these findings. Samples are small, G1
especially ($n{=}20$), so metrics are sensitive to individual
outcomes and we emphasize effect sizes over significance tests. The
groups are at different maturity: 90.0\% of G1 scholars have reached a
determined outcome, against 68.0\% of G2 and 76.9\% of G3, so baseline
rates may shift as more resolve. 
The cost analysis omits administrative overhead, which is higher for the CC pathway. 
Finally, results come from a single institution in one U.S.\ region; transferability depends on local articulation rules, institutional partnerships, and access to government cybersecurity employers.

\pseudosection{Open Problems.}
Three questions remain open for the community: how the pathway
fared at the other institutions that piloted it, how NSF itself assessed
the model, and how scholars from the different pathways ultimately
performed in their government roles.
SFS is a U.S.\ program, but similar bonded public-service scholarships exist elsewhere, including Singapore's Smart Nation Scholarship~\cite{singapore_sns_csa} and Malaysia's JPA scholarships~\cite{malaysia_jpa_agreement}. The lessons here on partner selection, articulation, and early internships may apply more generally.

%% file: sections/s5-recommendations.tex
\section{Recommendations}
\label{sec:recs}

Our experience suggests the following guidance for programs, funding agencies, and students.

\pseudosection{Select CC partners deliberately and differentiate support.} 
Partner choice was associated with most of the academic risk we observed. Before extending to a new partner, weigh the college's cybersecurity-curriculum alignment
and CAE designation, the availability of an AS/AA (rather than AAS)
transfer track, the strength of existing articulation agreements, and
the partner's baseline retention environment, which sets a realistic
expectation for SFS outcomes. Because those baselines differ, identical
support across partners underserves the higher-need one. A partner whose students come from college-educated communities near federal employers
may take a lighter-touch model, while a partner whose students do not come from that context needs
earlier academic monitoring, early internship brokering, and transfer advising.

\pseudosection{Verify articulation before inducting.}
Credit loss at transfer is among the strongest documented predictors of non-completion~\cite{monaghan2015community}. Programs should audit every transfer pathway course by course \emph{before} inducting CC scholars, and negotiate articulation amendments or bridge modules (e.g., summer prerequisite-math intensives) rather than assume students will absorb the loss.
The academic difficulty we observed was
concentrated in a few scholars who declined sharply after transfer. 
We propose, but did not test, a mandatory GPA checkpoint after the first post-transfer
semester that triggers advising or course-load adjustment. Such a checkpoint would flag a sharp decline while intervention is still possible.

\pseudosection{Treat the first internship as a priority milestone.}
Internship completion is the single strongest correlate of placement in
our data. Programs should help scholars secure a government internship, at any level, as early as feasible, including while still at the CC. A scholar who has neither stabilized academically (e.g., a GPA of 3.0 or above after the first post-transfer semester) nor
secured an internship by the second university semester warrants 
intensive support. 
Students who intend to transfer into CS or CE should pursue the AS track, whose heavier mathematics and science core eases the prerequisite chain, over the AAS, and should make an internship the first-year goal.

\pseudosection{Funders: Judge cost in context.}
Section 4 shows that the 40\% per-scholar premium buys a more diverse cohort and about twice the service per placed graduate. On a per-expected-service-year basis its cost is
competitive with the standard pathway and, for the stronger partner,
below it. Cost per service-year, together with diversity and pipeline expansion, is a better basis for comparison than per-scholar cost. Funders should likewise
read the pathway's longer time to first placement (driven partly by a
higher share of permanent residents facing clearance delays) as largely a consequence of clearance rules rather than a performance shortfall.

%% file: sections/s6-conclusion.tex
\section{Conclusion}
\label{sec:conclusion}

We analyzed UMBC's experiment extending SFS scholarships upstream to two partner CCs, inducting scholars while still at the CC and supporting transfer to UMBC. The pathway broadened access and lengthened government-service commitments while maintaining comparable graduation, internship participation, and cybersecurity-course performance. It incurred higher per-scholar cost, 
greater partner/transfer administration,
slower placement, and the risk of selecting scholars a year earlier with less information about them, with academic difficulty concentrated in one partner and in AAS rather than AS/AA transfer tracks.
The results suggest that CC induction can be viable when programs select partners deliberately, verify articulation before induction, and intervene early on academic progress and internships. Programs and funders should evaluate the pathway by service yield, diversity, pipeline expansion, and placement outcomes, not by per-scholar cost alone.